\documentclass[aps,prl,reprint,superscriptaddress,amsmath,amssymb]{revtex4-2}

\usepackage{graphicx}
\usepackage{array}
\usepackage{bm}
\usepackage[colorlinks=true,allcolors=blue]{hyperref}

\newcommand{\dd}{\mathrm{d}}
\newcommand{\kB}{k_{\mathrm{B}}}
\newcommand{\Fth}{F_{\mathrm{th}}}
\newcommand{\Fex}{F_{\mathrm{ex}}}
\newcommand{\Sx}{S_x^{\mathrm{FDT}}}
\newcommand{\Teff}{T_{\mathrm{eff}}}
\newcommand{\Idot}{\dot{I}}

\begin{document}

\title{Information-weighted dissipation and the thermal noise of precision measurements}

\author{Yutaro Enomoto}
\email[]{enomoto.yutaro@jaxa.jp}
\affiliation{Institute of Space and Astronautical Science, Japan Aerospace Exploration Agency, 3-1-1 Yoshinodai, Chuo-ku, Sagamihara City, Kanagawa 252-5210, Japan}

\date{\today}

\begin{abstract}
In precision measurements, damping stabilizes a test mass at the cost of additional thermal noise, as dictated by the fluctuation-dissipation theorem. We derive the thermal-noise spectrum conditioned on a continuous record of the dissipation channels, unifying earlier proposals to monitor and subtract thermal forces. For linear Gaussian systems with independent channels and channel-specific records, the conditional spectrum retains the dissipation-based form of the theorem, with the contribution of each recorded channel reduced by $e^{-\iota}$, where $\iota$ is the mutual information per unit bandwidth between its thermal force and its record. For a viscously damped oscillator, this result is equivalent to a fluctuation theorem conditioned on the record, in which the predictable part of the thermal force acts as a known drive. For arbitrary signal-independent records, the integrated reduction is bounded by the mutual information rate offline and by the directed information rate in real time. For an electrostatic damper, offline estimation from the electrode voltage reaches this bound while the test mass remains damped, whereas an artificial cold resistor, which feeds the same voltage back to produce the damping, does not.
\end{abstract}

\maketitle

Thermal noise limits precision measurements such as gravitational-wave detectors, in which it arises from the Brownian motion of the test masses and their suspensions~\cite{Levin1998,Saulson1990}. It also limits the torsion pendulums used to test the gravitational reference sensors of space-borne detectors~\cite{Carbone2003}. Damping stabilizes suspended optics and keeps resonances within the dynamic range of the sensors~\cite{Strain2012,vanDongen2023,Somiya2002}, but by the fluctuation-dissipation theorem (FDT)~\cite{Callen1951,Kubo1966} every dissipation channel also contributes thermal noise. In the form given by Levin~\cite{Levin1998}, the one-sided power spectral density (PSD) of a displacement $x$ coupled to loss channels $j$ at temperatures $T_j$ is
\begin{equation}
  \Sx(f) = \frac{8\kB}{\Omega^2}\sum_j T_j\,\frac{\mathcal{P}_j(f)}{F_0^2},
  \label{eq:levin}
\end{equation}
where $\Omega = 2\pi f$ and $\mathcal{P}_j$ is the time-averaged power dissipated in channel $j$ when a force $F_0\cos\Omega t$ acts on $x$. Equation~\eqref{eq:levin} gives the unconditional spectrum, which assumes that nothing is known about the thermal forces beyond their statistics.

Several schemes use auxiliary measurements to obtain such knowledge. Cold damping introduces friction through position feedback~\cite{Courty2001,Vitali2002}, and artificial cold resistors synthesize low-noise impedances using amplifiers~\cite{Oide1978,Forward1982,Song2018,Song2021}. Cella proposed offline subtraction of mirror thermal noise using auxiliary beams and generalized Levin's approach to calculate the relevant coherence~\cite{Cella2018}. Offline subtraction with witness sensors is also used for other noise sources in gravitational-wave detectors~\cite{Driggers2019}.

These schemes exploit information about the thermal force, either offline or in real time. In information thermodynamics~\cite{Parrondo2015,Sagawa2008,Sagawa2010,Sagawa2012}, the violation of the FDT under feedback has been related to dissipation~\cite{Harada2005} and to mutual information~\cite{Ito2011}. Recent experiments have used information from a particle's motion to extract work from hidden bath degrees of freedom~\cite{Muruga2026} or to condition hydrodynamic Brownian motion~\cite{Boynewicz2026}. In control theory, the information gathered by a controller limits the entropy reduction it can achieve~\cite{Touchette2000}, and side information on a disturbance relaxes Bode's sensitivity integral by an information rate~\cite{Martins2007}, within a broader information-theoretic theory of feedback limitations~\cite{Martins2008,Ishii2011,Fang2017}. Maxwell's demon in statistical physics, disturbance rejection in control theory, and noise subtraction in precision measurements thus share a common structure: information on a fluctuating force limits how much of its effect can be removed.

In this Letter, we place these schemes in a single framework based on dissipation and information. We show that, for independent Gaussian channels with channel-specific records, the conditional thermal-noise spectrum retains the form of the FDT, with each channel weighted by the information about its thermal force. This expresses the dissipation-based approach to thermal-noise subtraction~\cite{Cella2018} through the parallel combination of the bath and sensor-noise temperatures and interprets the resulting reduction in terms of information. For a single-channel viscously damped Gaussian oscillator, we establish the equivalence with a conditioned fluctuation theorem. We also derive information-theoretic bounds on offline estimation and real-time feedback for Gaussian thermal forces and arbitrary signal-independent records.

Table~\ref{tab:schemes} classifies the auxiliary-channel schemes by where the record is taken and how it is used. A system-side record observes the test mass, or a field overlapping its thermal deformation; a bath-side record observes the dissipation channel itself. The record is used either offline, from the whole data set, or in real time, in a feedback loop. Subtraction of a bath-side record from the output was proposed for the suspension fibers of gravitational-wave detectors~\cite{Braginsky1999,Santamore2001}, and a related feedforward stage was described for an electrostatically damped MEMS accelerometer~\cite{DeWall2024}; to our knowledge, its general relation to dissipation and information and its limits relative to real-time schemes have not been established. For an electrostatic damper, offline estimation from the electrode voltage relaxes the trade-off between damping and thermal noise set by Eq.~\eqref{eq:levin} and reaches the information bound derived below, whereas an artificial cold resistor, which feeds the same voltage back to produce the damping, does not.

\begin{table}[b]
\caption{Auxiliary-channel schemes for thermal-noise reduction, classified by where the record is taken (system or bath side) and how it is used. Offline use is bounded by the mutual information rate, Eq.~\eqref{eq:bound}, and real-time use by the directed information rate, Eq.~\eqref{eq:fb}.}
\label{tab:schemes}
\begin{ruledtabular}
\begin{tabular}{l>{\raggedright\arraybackslash}p{0.43\columnwidth}>{\raggedright\arraybackslash}p{0.37\columnwidth}}
 & offline & real time \\
\hline
system & readout or \mbox{auxiliary beams} \cite{Wang2023,Cella2018} & cold damping~\cite{Courty2001,Vitali2002} \\
bath & fiber monitoring~\cite{Braginsky1999,Santamore2001} & \mbox{cold resistors} \cite{Oide1978,Song2021} \\
\end{tabular}
\end{ruledtabular}
\end{table}

\begin{figure}[t]
  \centering
  \includegraphics[width=\columnwidth]{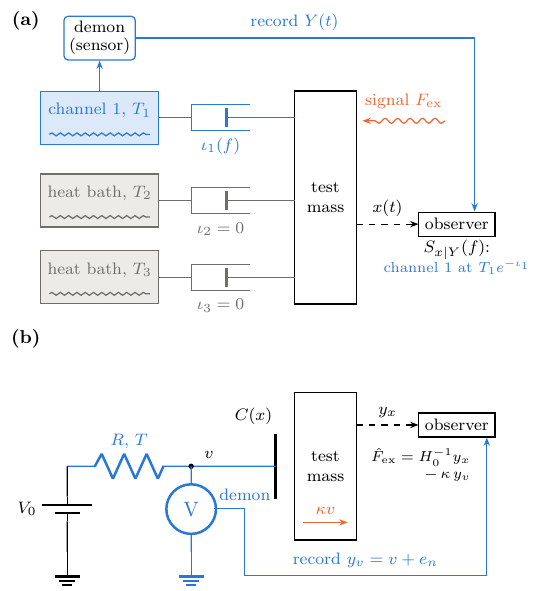}%
  \caption{(a) A test mass coupled to several dissipation channels and a signal force $\Fex$. An auxiliary sensor (demon) records channel~1, reducing its contribution to the conditional noise spectrum by $e^{-\iota_1(f)}$ without changing the test-mass dynamics. Unrecorded channels retain their unconditional contributions. (b) Electrostatic realization: the electrode voltage of a circuit with resistance $R$ at temperature $T$ is measured to reconstruct the signal from $y_x$ and $y_v$ [Eq.~\eqref{eq:recon}].}
  \label{fig:concept}
\end{figure}

\textit{Information-weighted thermal noise.}---Consider the displacement $\tilde{x} = H(\tilde{F}_{\mathrm{ex}} + \tilde{F}_{\mathrm{th}})$, with $\Fex$ the signal and $\Fth$ the thermal force. Let channel $j$ carry its force through a collective variable $q_j$, such as a current or a voltage, with thermal fluctuation $S_{q_j} = 4\kB T_j D_j$, where $D_j$ is the dissipation coefficient of the channel at that port, such as a resistance. An auxiliary sensor records $y_j = q_j + n_j$ with noise $S_{n_j}$ (Fig.~\ref{fig:concept}), which we express as a noise temperature referred to the dissipation of the channel,
\begin{equation}
  T_{n,j}(f) \equiv \frac{S_{n_j}(f)}{4\kB D_j(f)}.
  \label{eq:tn}
\end{equation}
$T_{n,j}$ is an equivalent noise temperature, not a thermodynamic temperature. We assume Gaussian statistics, independent bath forces, one record per channel, and additive sensor noises independent of the baths and of each other. The response of $q_j$ to the motion of the test mass, such as a back electromotive force, is a known function of $x$ and is removed with the main readout, provided that the readout noise introduced by this subtraction is negligible (see Supplemental Material~\cite{SM}).

Under these assumptions, conditioning acts channel by channel. Since $q_j$ and its force are fully coherent, the conditional spectrum of $q_j$ is $S_{q_j}S_{n_j}/(S_{q_j}+S_{n_j}) = 4\kB D_j\,T_jT_{n,j}/(T_j+T_{n,j})$, the spectrum of a channel at the parallel combination of $T_j$ and $T_{n,j}$. Inserting this into Eq.~\eqref{eq:levin} gives
\begin{equation}
  S_{x|Y}(f) = \frac{8\kB}{\Omega^2}\sum_j T^{\mathrm{eff}}_j\,\frac{\mathcal{P}_j}{F_0^2},
  \qquad
  \frac{1}{T^{\mathrm{eff}}_j} = \frac{1}{T_j} + \frac{1}{T_{n,j}} .
  \label{eq:main}
\end{equation}
Equation~\eqref{eq:main} retains the dissipation-based form of Eq.~\eqref{eq:levin}. For a single channel, it reproduces the harmonic-mean residual found for suspension-fiber monitoring~\cite{Santamore2001}. An unrecorded channel retains its unconditional FDT contribution ($T_{n,j}\to\infty$), whereas a noiseless record eliminates that contribution. Back-action of the sensor on the channel is part of the recorded force and adds to $T_j$. When a record is coupled to several channels, Eq.~\eqref{eq:main} becomes a Schur complement of the temperature-weighted dissipation matrix, which extends the cross-dissipation formula of Cella~\cite{Cella2018} to channels at different temperatures~\cite{SM}.

The reduction is determined by the mutual information. Writing $T^{\mathrm{eff}}_j = T_j e^{-\iota_j}$, we find
\begin{equation}
  \iota_j(f) = \ln\!\left(1 + \frac{T_j}{T_{n,j}}\right) = -\ln\!\left[1 - |C_j(f)|^2\right],
  \label{eq:iota}
\end{equation}
where $|C_j|^2$ is the magnitude-squared coherence between the force of channel $j$ and its record. This is the mutual information per unit bandwidth~\cite{Gelfand1957,Pinsker1964}, or equivalently per complex Fourier mode, in the form $\ln(1+\mathrm{SNR})$ with $\mathrm{SNR}=T_j/T_{n,j}$. The subtraction efficiency of Ref.~\cite{Cella2018} is $1 - e^{-\iota}$. Equation~\eqref{eq:main} is the result of noncausal Wiener filtering~\cite{Wiener1949}, expressed in terms of dissipation and information.

\textit{Conditioned fluctuation theorem.}---To interpret Eqs.~\eqref{eq:main} and \eqref{eq:iota} thermodynamically, consider a viscously damped oscillator coupled to a single bath at temperature $T$, with a Gaussian thermal force and a linear Gaussian record. Without a record, the Crooks-type relation~\cite{Crooks1999} for periodic paths reads $\ln (P[x]/\bar{P}[\bar{x}]) = \beta W$, with the reversed path $\bar{x}(t) = x(\tau - t)$ under the reversed protocol, $\beta = 1/\kB T$, and the work $W = \int \Fex \dot{x}\,\dd t$. It implies the integral fluctuation relation $\langle e^{-\beta W}\rangle = 1$ of Jarzynski type~\cite{Jarzynski1997}, which for Gaussian $W$ is equivalent to $\langle W\rangle = \beta\,\mathrm{Var}(W)/2$. Required for arbitrary $\Fex$, this relation is equivalent to Eq.~\eqref{eq:levin} for a single channel. Conditioning on $Y$ splits the thermal force into the conditional mean $\hat{F} = \langle\Fth\rangle_Y$ and a residual with the spectrum $S_F e^{-\iota}$. We compare with the dual process $\bar{P}$, in which oscillator, bath, and sensor are time reversed together, analogous to the adjoint dynamics of Refs.~\cite{Hatano2001,Esposito2010} and to the treatment of non-Markovian feedback~\cite{Munakata2014}; for a sensor without phase delay, this is the same apparatus run under the reversed protocol. Bayes' rule and the Gaussian path probabilities with the residual spectrum of Eq.~\eqref{eq:main} give, up to boundary terms~\cite{SM},
\begin{equation}
  \begin{gathered}
  \ln\frac{P[x|Y]}{\bar{P}[\bar{x}|\bar{Y}]} = \beta W + \Delta i \equiv \beta W_\iota,\\
  W_\iota = \int_{-\infty}^{\infty}\!\frac{\dd\Omega}{2\pi}\, \frac{T}{\Teff}\, \tilde{\mathcal{F}}^*\, i\Omega\, \tilde{x},
  \end{gathered}
  \label{eq:ft}
\end{equation}
where $\mathcal{F} = \Fex + \hat{F}$ and $\Delta i = i[x;Y] - \bar{\imath}[\bar{x};\bar{Y}]$ is the change of the stochastic mutual information under time reversal. For this Gaussian oscillator, Eq.~\eqref{eq:main} implies $\langle e^{-\beta W_\iota}\rangle_{x|Y}=1$, or equivalently $\langle W_\iota\rangle_{x|Y}=\beta\,\mathrm{Var}_{x|Y}(W_\iota)/2$. Conversely, imposing the latter relation for arbitrary $\Fex$ at fixed $Y$ recovers Eq.~\eqref{eq:main}. The result is related to the generalized fluctuation-dissipation relations of information thermodynamics~\cite{Sagawa2010,Sagawa2012}, but concerns a record of the bath rather than feedback on the system.

Conditioning assigns the predictable force $\hat{F}$ to the protocol, as a known drive, and the residual force to the fluctuating heat contribution, characterized by $\Teff(\Omega)$~\cite{Zamponi2005}. Both the protocol contribution and the weight $T/\Teff=e^\iota$ enter $\Delta i=\beta(W_\iota-W)$. This decomposition concerns the conditioned path ensemble, not the physical system, whose bath temperature and dissipation are unchanged; accordingly, $W_\iota$ is not the physical work. Although the dual sensor may be noncausal, the integral theorem follows from the normalization of the dual path measure, as for fluctuation theorems with a freely chosen backward process~\cite{Strasberg2019}, and can be tested with forward-process quantities alone~\cite{SM}. Since no physical cooling or work extraction is involved, the thermodynamic cost of recording and erasing the record~\cite{Parrondo2015} does not enter the noise budget.

\textit{Information-theoretic bounds.}---The stochastic mutual information in Eq.~\eqref{eq:ft} averages to $I(x;Y) = I(\Fth;Y)$, since at fixed $\Fex$ the path $x$ is an invertible linear function of $\Fth$. The same mutual information limits the noise reduction for arbitrary records. Let $F_{\mathrm{est}}[Y]$ be an arbitrary estimate of a Gaussian thermal force $\Fth$ from a signal-independent record $Y$, including nonlinear or quantized measurements. Denote the spectrum of the stationary residual $H(\Fth-F_{\mathrm{est}})$ by $S_{\mathrm{res}}$. When the whole record is available, the data processing inequality and the maximum entropy property of Gaussian processes give~\cite{SM}
\begin{equation}
  \int_0^\infty \ln\frac{S_{\mathrm{res}}(f)}{\Sx(f)}\,\dd f \;\ge\; -\Idot(\Fth;Y),
  \label{eq:bound}
\end{equation}
with $\Idot$ the mutual information rate in nats per second. For jointly Gaussian forces and records, the conditional-mean estimator saturates Eq.~\eqref{eq:bound}, since $\ln(S_{x|Y}/\Sx)=-\iota_{\mathrm{tot}}(f)$ and $\Idot=\int_0^\infty\iota_{\mathrm{tot}}(f)\,\dd f$~\cite{Gelfand1957,Pinsker1964}. Here $\iota_{\mathrm{tot}}$ is determined by the multiple coherence between the total thermal force and all records; it equals $\iota_j$ for a single recorded channel but is not the sum of the channel-wise $\iota_j$~\cite{SM}. The bound constrains the geometric mean of the residual spectrum, not each frequency separately. It has the form of a Shannon lower bound~\cite{Cover2006} relative to the FDT spectrum, and provides an estimation counterpart to the information-theoretic Bode integral~\cite{Martins2007}.

In real-time feedback, the actuator force applied at time $t$ may depend only on the record up to $t$, and the record may depend on $x$. Since feedback also changes the response to the signal, we compare signal-referred spectra. The chain rule of entropy then replaces the mutual information by the directed information~\cite{Massey1990,Weissman2013,SM},
\begin{equation}
  \int_0^\infty \ln\frac{S^{\mathrm{fb}}_{\mathrm{res}}(f)}{\Sx(f)}\,\dd f \;\ge\; -\Idot(Y\!\to\!\Fth),
  \label{eq:fb}
\end{equation}
where $I(Y^N\!\to\!F^N) = \sum_t I(Y^t;F_t\,|\,F^{t-1})$ is the information on the present force contained in the record up to the present time; the causal ordering within a time step is specified in the Supplemental Material~\cite{SM}. By the conservation law of directed information~\cite{Massey2005}, $\Idot(\Fth;Y) - \Idot(Y\!\to\!\Fth)$ is the rate of information that reaches the record after the force has acted, which is usable offline but not in a loop; for a colored force, the same holds for its innovation process~\cite{SM}. Equation~\eqref{eq:fb} complements the bounds on feedback cooling~\cite{Sandberg2014,Horowitz2014,Munakata2014,Debiossac2020,Dechant2025}.

Both bounds assume that the record carries no information on the signal $\Fex$ beyond a known response to $x$, which is removed by combining the record with the main readout offline and does not affect the signal-referred residual in real time~\cite{SM}. Position feedback adds no information on the thermal force beyond the readout itself~\cite{Vitali2002,Harris2013}, whereas auxiliary beams provide information through their overlap with the thermal deformation field~\cite{Cella2018}. A bath-side sensor probes the force before it is filtered by the test-mass dynamics, and hence before it mixes with the signal.

\textit{Application to electrostatic damping.}---Consider a test mass facing an electrode of capacitance $C(x)$, biased at $V_0$ through a resistor $R$ at temperature $T$ [Fig.~\ref{fig:concept}(b)]. To linear order, the force is $\kappa v$, with $\kappa = (\dd C/\dd x)V_0$ and the electrode voltage
\begin{equation}
  v = \frac{V_{\mathrm{th}} - i\Omega R\kappa x}{1 + i\Omega RC}, \qquad S_{V_{\mathrm{th}}} = 4\kB TR .
  \label{eq:es}
\end{equation}
The second term gives the damping $\gamma = R\kappa^2/(1 + \Omega^2R^2C^2)$ and the first the thermal force $S_F = 4\kB T\gamma$~\cite{Oide1978}. For $\Omega RC \ll 1$, a larger $R$ gives stronger damping and, by the FDT, proportionally larger force noise.

An amplifier with voltage noise $e_n$ ($S_v$) and current noise $i_n$ ($S_i$) records the electrode voltage, $y_v = v + e_n$; its current noise flows through $R$ and adds $R i_n$ to the numerator of Eq.~\eqref{eq:es}. The main readout is $y_x = x + n_x$. With $H_0$ the response of the test mass excluding the electrostatic channel, we omit the thermal forces of the other channels for clarity and reconstruct the signal as
\begin{equation}
  \hat{F}_{\mathrm{ex}} = H_0^{-1} y_x - \kappa\, y_v = \Fex + H_0^{-1} n_x - \kappa\, e_n .
  \label{eq:recon}
\end{equation}
Equation~\eqref{eq:recon} cancels the entire force $\kappa v$, including thermal fluctuations, damping, and amplifier current-noise back-action, without changing the motion of the test mass. The damping-channel contribution to the reconstructed force-noise spectrum is thus $\kappa^2 S_v$, independent of $T$, $R$, and $\gamma$. The optimal combination follows Eq.~\eqref{eq:main} with the channel temperature $T + T_i$ and the sensor noise temperature $T_v$, where $T_v = S_v/(4\kB R)$ and $T_i = RS_i/(4\kB)$ for $\Omega RC \ll 1$~\cite{SM}.

An artificial cold resistor with a gain $G$ and a feedback resistor $R(1+G)$ presents the same impedance $R$, and hence the same damping, with the noise temperature
\begin{equation}
  T' = \frac{T}{1+G} + T_v\left(\frac{G}{1+G}\right)^{2} + T_i ,
  \label{eq:cold}
\end{equation}
obtained from the Th\'evenin equivalent at its input~\cite{Oide1978,Song2021,SM}. It uses the same record, the electrode voltage, but feeds it back to produce the damping. This record is instantaneous, so the mutual and directed information coincide, and the gap to the floor of Eq.~\eqref{eq:fb} is not due to late information. Instead, the thermal current and the motion current that produces the damping enter the same node, so the loop cannot cancel one without the other; lowering its noise lowers its damping, and fixing its damping leaves the back-action $R i_n$ uncancelled~\cite{SM}. For $G\to\infty$, the force noise $4\kB T'\gamma$ approaches $\kappa^2S_v + \gamma^2 S_i/\kappa^2$, which exceeds the directed-information floor $\approx\kappa^2 S_v$ by $1+T_i/T_v$; the second term grows with the damping. Minimizing $T'$ over $R$ gives the limit of Song and Kish, $(S_vS_i)^{1/2}/(2\kB)$ at the noise-matched impedance $R = (S_v/S_i)^{1/2}$~\cite{Song2021}, which applies to the physical noise of the synthesized resistor, not to a reconstructed signal.

\begin{figure}[t]
  \centering
  \includegraphics[width=\columnwidth]{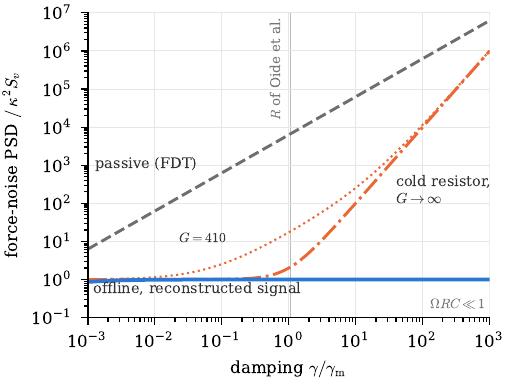}%
  \caption{Force-noise PSD contributed by an electrostatic damping channel, referred to the signal. Horizontal axis: damping $\gamma = R\kappa^2$, normalized by its value $\gamma_{\mathrm{m}} = \kappa^2 (S_v/S_i)^{1/2}$ at the noise-matched impedance; vertical axis: PSD normalized by $\kappa^2 S_v$. The coupling $\kappa$ is fixed, $\Omega RC \ll 1$, $T = 290$~K, and the amplifier is that of Ref.~\cite{Oide1978} ($S_v = 5\times10^{-19}$~V$^2$/Hz and $S_i = 1.3\times10^{-29}$~A$^2$/Hz above 200~Hz). Dashed gray: passive damping (FDT). Dash-dotted and dotted orange: physical noise of an artificial cold resistor with $G\to\infty$ and with $G = 410$ as in Ref.~\cite{Oide1978}, Eq.~\eqref{eq:cold}. Solid blue: residual of the damping channel in the reconstructed signal for the optimal Gaussian estimate, Eq.~\eqref{eq:main}; the simple reconstruction, Eq.~\eqref{eq:recon}, gives $\kappa^2 S_v$. Vertical line: resistance of the cold resistor of Ref.~\cite{Oide1978}, not a measured noise level.}
  \label{fig:tradeoff}
\end{figure}

Figure~\ref{fig:tradeoff} compares passive damping, the cold resistor, and offline reconstruction for the amplifier of Ref.~\cite{Oide1978}, with the damping normalized by its value at the noise-matched impedance, $\gamma_{\mathrm{m}} = \kappa^2(S_v/S_i)^{1/2}$. The damping-channel contribution to the reconstructed signal is lower than the noise of the cold resistor by about a factor of two at $\gamma = \gamma_{\mathrm{m}}$ and by approximately $(\gamma/\gamma_{\mathrm{m}})^2$ at stronger damping.

Unlike physical noise suppression with a cold resistor, offline subtraction requires calibration of the force reconstruction. To reach the residual $\kappa^2 S_v$, the coupling $\kappa$ and the response $H_0$ must be known to a relative amplitude accuracy of about $(T_v/T)^{1/2}$, which is $1.2\%$ at $R = 2.1\times10^5~\Omega$, the resistance of the cold resistor of Ref.~\cite{Oide1978}, and $5.6\times10^{-4}$ at $R = 10^8~\Omega$~\cite{SM}. Drifts of $V_0$ and the nonlinearity of $C(x)$ enter the same budget.

\textit{Discussion and conclusion.}---The method applies wherever the variable that carries a thermal force can be recorded. Electrical channels are the most accessible. In the gravitational reference sensors of space-borne detectors, actuation voltage noise contributes to the force noise, and the commanded forces are subtracted in post-processing~\cite{Armano2024}; subtracting the measured instead of the commanded electrode voltage would replace this contribution by the voltmeter noise. The benefit in the millihertz band depends on the $1/f$ noise of the voltmeter and on the calibration of $\kappa$, which remain to be quantified.
The eddy-current Brownian motion of torsion pendulums has recently been measured against the FDT~\cite{Fu2025}; an analogous setup with a coil--magnet damper, whose current can be recorded, would test Eqs.~\eqref{eq:main} and \eqref{eq:recon} directly. Optical loss ports in gravitational-wave detectors are an intermediate case, because only the light leaving some of them can be collected. Recording that light with efficiency $\eta$ reduces the contribution of that loss to the quantum limit of Ref.~\cite{Miao2019} by the factor $1-\eta$~\cite{SM}. Internal friction and residual-gas damping are the least accessible, although auxiliary beams can provide information on the former through the thermal deformation field~\cite{Cella2018}.

For linear Gaussian systems with independent dissipation channels and channel-specific records, the conditional thermal-noise spectrum retains the dissipation-based form of the FDT, with each recorded channel weighted by the available information. For a single channel, this is equivalent to a fluctuation theorem in which the predictable part of the thermal force acts as a known drive. Mutual and directed information bound the attainable noise reduction offline and in real time, respectively, for Gaussian thermal forces and arbitrary signal-independent records. These results relax the trade-off between damping and thermal noise, allowing a test mass to remain damped without carrying the associated thermal noise into the reconstructed signal. In an artificial cold resistor, by contrast, the loop cancels the thermal current together with the motion current that produces the damping. Since the dissipation-based form is retained, the benefit of recording a channel follows from the dissipation calculation already used in thermal-noise budgets. Dissipation channels that can be read out, such as electrical circuits and collectable optical loss ports, thus become a design resource for precision measurements rather than a fixed noise cost.

\begin{acknowledgments}
The author thanks K.~Izumi, K.~Somiya, K.~Komori, T.~Kawasaki, S.~Takano, and S.~Shibai for discussions.
\end{acknowledgments}

\textit{Data availability.}---The source code that reproduces the numerical checks in the Supplemental Material and Fig.~\ref{fig:tradeoff} is publicly available~\cite{Code}.

\textit{AI use disclosure.}---The research idea and the research question originated with the author, who also set the framing, chose the results to report, and directed each step. The author used Claude (Anthropic; Claude Opus 5.5 and Claude Fable 5.2) to assist in (i) deriving and checking the results in the main text and the Supplemental Material, (ii) writing the Python code for the numerical checks and Fig.~\ref{fig:tradeoff} and the TikZ code for Figs.~\ref{fig:concept} and S1, (iii) searching the literature and verifying bibliographic data, and (iv) drafting and revising the text. ChatGPT (OpenAI; GPT-6.2 Sol) provided critical comments on the manuscript. The author re-derived the main results [Eqs.~\eqref{eq:main}--\eqref{eq:cold}], checked the numerical results against the analytic expressions and the cited results against the original publications, and takes full responsibility for the content.

\end{document}


\sloppy
\maketitle
\tableofcontents

\noindent Conventions: one-sided spectra $S(f)$ unless stated, $\Omega = 2\pi f$, information in nats. Equation numbers without ``S'' refer to the main text. The Python scripts that reproduce the numerical checks (named in each section) and Fig.~2 of the main text are available at \url{https://github.com/yutaro-enomoto/info-weighted-fdt} and archived at Zenodo~\cite{Code}.

\section*{S1. Conditional noise from the temperature-weighted dissipation matrix}
\addcontentsline{toc}{section}{S1. Conditional noise from the temperature-weighted dissipation matrix}

\paragraph{Cross-dissipation at several temperatures.}
Cella showed that, at a single temperature, the cross-spectrum of two observables $a$ and $b$ follows from the power dissipated when the generalized forces conjugate to $a$ and $b$ act together~\cite{Cella2018}:
\begin{equation}
  S_{ab}(f) = \frac{8\kB T}{\Omega^2 F_0^2}\, \mathcal{P}^{ab},\qquad
  \mathcal{P}^{ab} \equiv \tfrac12\left(\mathcal{P}^{a+b} - \mathcal{P}^{a} - \mathcal{P}^{b}\right),
\end{equation}
with $\mathcal{P}^{a+b}$ the dissipated power under both probes in phase (the imaginary part follows with probes in quadrature). When the dissipation is shared by channels $j$ at different temperatures $T_j$, each channel is in local equilibrium and its fluctuating force obeys the FDT at $T_j$; the transfer from the noise source of channel $j$ to an observable equals, by reciprocity, the response of channel $j$ to a probe at that observable, which is Levin's argument applied channel by channel~\cite{Levin1998}. Hence
\begin{equation}
  S_{ab}(f) = D_{ab}(f) \equiv \frac{8\kB}{\Omega^2 F_0^2} \sum_j T_j\, \mathcal{P}_j^{ab},
  \label{eq:Dmat}
\end{equation}
where $\mathcal{P}_j^{ab}$ is the cross term of the power dissipated in channel $j$. A sensor whose noise is of thermal origin is one more channel; an amplifier is represented by its noise temperatures. For gyroscopic couplings, such as coil--magnet actuators, reciprocity is replaced by the Onsager--Casimir relation, and one of the two probes acts on the time-reversed system; the electrostatic transducer considered here is reciprocal.

\paragraph{Schur complement.}
For jointly Gaussian observables, the spectrum of $x$ conditioned on records $Y = (y_1,\dots)$ is the Schur complement
\begin{equation}
  S_{x|Y} = D_{xx} - D_{xY}\, D_{YY}^{-1}\, D_{Yx},
  \label{eq:schur}
\end{equation}
which contains only dissipation and temperatures. Correlated imprecision and back-action noises of a sensor (e.g., $S_{vi}\neq 0$ for an amplifier) are included by retaining the full covariance matrix in Eq.~\eqref{eq:schur}. This is the multi-temperature extension of the single-temperature subtraction efficiency of Ref.~\cite{Cella2018}.

\paragraph{Independent channel measurements.}
Let channel $j$ act on $x$ through the force $F_j = g_j q_j$, where $q_j$ is a collective variable with thermal fluctuation $S_{q_j} = 4\kB T_j D_j$, so that $\Fth = \sum_j F_j$ and $\tilde{x} = H(\tilde{F}_{\mathrm{ex}} + \tilde{F}_{\mathrm{th}})$. Let $y_j = q_j + n_j$ with $S_{n_j} = 4\kB T_{n,j} D_j$ [Eq.~(2)]. The derivation of Eq.~(3) takes four steps.

\textit{(a) Factorization.} Assume that each record is coupled only to its own channel and that the sensor noises are independent of the baths and of each other. Back-action of the sensor that acts on $q_j$ is part of the recorded force and therefore adds to $S_{q_j}$, i.e., to $T_j$. Then
\begin{equation*}
  D_{x y_j} = H g_j S_{q_j}, \qquad D_{y_j y_k} = \delta_{jk}\left(S_{q_j} + S_{n_j}\right),
\end{equation*}
so that $D_{YY}$ is diagonal and Eq.~\eqref{eq:schur} splits into a sum over channels,
\begin{equation*}
  S_{x|Y} = D_{xx} - \sum_j \frac{|D_{x y_j}|^2}{D_{y_j y_j}}
  = |H|^2\Bigl[\,\sum_{k\notin\mathrm{rec}} S_{F_k} + \sum_{j\in\mathrm{rec}} S_{F_j|y_j}\Bigr],
  \qquad S_{F_j} = |g_j|^2 S_{q_j},
\end{equation*}
where rec is the set of recorded channels.

\textit{(b) Scalar conditioning.} For each recorded channel,
\begin{equation*}
  S_{F_j|y_j} = S_{F_j} - \frac{|S_{F_j y_j}|^2}{S_{y_j y_j}}, \qquad
  S_{F_j y_j} = g_j S_{q_j}, \qquad
  |S_{F_j y_j}|^2 = |g_j|^2 S_{q_j}^2 = S_{F_j} S_{q_j}.
\end{equation*}
The last equality holds because $F_j$ is a linear function of $q_j$, so that the two are fully coherent and the Cauchy--Schwarz inequality becomes an equality. Hence
\begin{equation*}
  S_{F_j|y_j} = S_{F_j}\left(1 - \frac{S_{q_j}}{S_{q_j} + S_{n_j}}\right) = S_{F_j}\,\frac{S_{n_j}}{S_{q_j} + S_{n_j}}.
\end{equation*}

\textit{(c) Cancellation of $D_j$.} Because $T_{n,j}$ is defined in Eq.~(2) with the same dissipation coefficient $D_j$ as the thermal fluctuation,
\begin{equation}
  \frac{S_{n_j}}{S_{q_j} + S_{n_j}} = \frac{4\kB T_{n,j} D_j}{4\kB (T_j + T_{n,j}) D_j} = \frac{T_{n,j}}{T_j + T_{n,j}}.
  \label{eq:parallel}
\end{equation}
Referring the sensor noise to the dissipation of the channel therefore makes the reduction factor depend on temperatures only.

\textit{(d) Dissipation-based representation.} Setting $a = b = x$ in Eq.~\eqref{eq:Dmat}, the contribution of channel $j$ is $|H|^2 S_{F_j} = (8\kB/\Omega^2 F_0^2)\,T_j \mathcal{P}_j$. Therefore
\begin{equation*}
  |H|^2 S_{F_j|y_j} = \frac{8\kB}{\Omega^2 F_0^2}\,\frac{T_j T_{n,j}}{T_j + T_{n,j}}\,\mathcal{P}_j = \frac{8\kB}{\Omega^2 F_0^2}\,T_j^{\mathrm{eff}} \mathcal{P}_j,
  \qquad \frac{1}{T_j^{\mathrm{eff}}} = \frac{1}{T_j} + \frac{1}{T_{n,j}}.
\end{equation*}
Multiplying $S_{q_j}$ by $T_{n,j}/(T_j + T_{n,j})$ is the same as replacing $T_j$ by $T_j^{\mathrm{eff}}$, and summing over channels gives Eq.~(3).

In the two limits of the sensor noise, the channel is unchanged for $T_{n,j}\to\infty$, and for $T_{n,j}\to 0$ its term vanishes while all other channels remain, so $S_{x|Y}$ vanishes only if channel $j$ is the only noise source. A noiseless record thus removes the channel from the conditional noise budget, as stated in the main text.

\paragraph{Removing the response to the motion.}
In general $q_j$ also responds to $x$ (back electromotive force). With $y_j = q_{\mathrm{th}} + b\,x + n_j$ and the main readout $y_x = x + n_x$, the combination $\zeta = y_j - b\,y_x = q_{\mathrm{th}} + n_j - b\,n_x$ contains no signal and the map $(y_x, y_j)\mapsto(y_x, \zeta)$ is invertible, so no information is lost (a null-stream construction). The leakage term $|b|^2 S_{n_x}$ is small relative to $S_q+S_n$ when $|b|^2 S_{n_x}\ll S_q+S_n$. Equation~(3) neglects readout noise; when its contribution to the residual is nonnegligible, the full covariance of the signal-referred readouts must be retained.

A sufficient condition for small leakage relative to the unconditioned channel noise follows from reciprocity. Let the flow variable $q$ of the channel, such as a current, be driven by an effort variable $e$, such as a voltage, through the admittance $\mathcal{Y}(\Omega)$, $q = \mathcal{Y}e$. The channel exerts the force $F = \kappa q$ on the test mass, and the motion induces $e = -i\Omega\kappa' x$; reciprocity (Onsager--Casimir) gives $|\kappa'| = |\kappa|$, and the sign of a gyrator-type coupling does not enter $|b|^2$. Then
\begin{equation*}
  b = -i\Omega\kappa'\mathcal{Y}, \qquad |b|^2 = \Omega^2|\kappa|^2|\mathcal{Y}|^2, \qquad
  S_q = 4\kB T\,\mathrm{Re}\,\mathcal{Y}\ \ (\text{FDT}), \qquad \gamma = |\kappa|^2\,\mathrm{Re}\,\mathcal{Y},
\end{equation*}
and the coupling constant drops out of the ratio,
\begin{equation*}
  \frac{|b|^2}{S_q} = \frac{\gamma\,\Omega^2}{4\kB T\cos^2\varphi}, \qquad \cos\varphi \equiv \frac{\mathrm{Re}\,\mathcal{Y}}{|\mathcal{Y}|}.
\end{equation*}
The condition $|b|^2 S_{n_x} \ll S_q$ therefore reads $S_{n_x} \ll (S_F/\gamma^2\Omega^2)\cos^2\varphi$ with $S_F = 4\kB T\gamma$. In words, the readout noise, converted to force through the damping, must be small compared with the thermal force of the channel. The two quantities are linked because how strongly the channel sees $x$ ($b$) and how strongly it damps $x$ ($\gamma$) are the same coupling by reciprocity, and the damping and the thermal noise of the channel ($S_q$) are linked by the FDT. If the other channels are passive, $\mathrm{Im}\,\chi^{-1} = \gamma_{\mathrm{tot}}\Omega$ with the total damping $\gamma_{\mathrm{tot}} \ge \gamma$, so that $|\chi| \le 1/(\gamma_{\mathrm{tot}}\Omega) \le 1/(\gamma\Omega)$ and
\begin{equation*}
  S_{n_x} \ll |\chi|^2 S_F\cos^2\varphi
  \;\Longrightarrow\;
  S_{n_x} \ll \frac{S_F}{\gamma^2\Omega^2}\cos^2\varphi
  \;\Longleftrightarrow\;
  |b|^2 S_{n_x} \ll S_q .
\end{equation*}
For a predominantly resistive admittance, the leakage is small relative to the unconditioned channel noise if the readout noise is much smaller than the channel thermal noise. For a reactive admittance the sufficient condition is stricter by $\cos^2\varphi$. If the condition fails, the full readout covariance must be used. A small leakage relative to the unconditioned channel noise need not be negligible relative to the much smaller reconstructed noise floor.

As an example, consider a coil--magnet damper. The coil current $I$ exerts the force $\alpha I$ on the test mass, and the motion induces the electromotive force $-i\Omega\alpha x$ in the coil circuit of impedance $Z_c = R + iX$, whose resistance $R$ is at temperature $T$. In the notation above, $\mathcal{Y} = 1/Z_c$, $\kappa = \kappa' = \alpha$, and $\cos^2\varphi = R^2/|Z_c|^2$, which is unity for $|X| \ll R$. The test mass has the response $H_0$ to all other forces, whose thermal part has the spectrum $S_{F,\mathrm{other}}$, and $\chi = (H_0^{-1} + i\Omega\alpha^2/Z_c)^{-1}$ is its response including the coil damping $\gamma = \alpha^2 R/|Z_c|^2$. The current is recorded as $y_I = q_{\mathrm{th}} + b\,x + n_I$, with the Johnson current $q_{\mathrm{th}}$ of spectrum $S_q = 4\kB TR/|Z_c|^2$, $b = -i\Omega\alpha/Z_c$, and the current-readout noise $S_{n_I}$. The optimal residual of the signal estimate, referred to $x$ through $\chi$, is
\begin{equation}
  S_{x|Y} = |\chi|^2 S_{F,\mathrm{other}} + \frac{|\chi|^2\alpha^2 S_q\,S_{n_I} + S_{n_x}\left(S_q\,|\chi/H_0|^2 + S_{n_I}\right)}{S_q + S_{n_I} + |b|^2 S_{n_x}},
  \label{eq:coil}
\end{equation}
which reduces to Eq.~(3) for $S_{n_x}\to 0$ and to an undamped oscillator ($H_0$) for $S_{n_I}\to 0$. A direct Schur-complement calculation agrees with Eq.~\eqref{eq:coil} to a relative error below $10^{-6}$ for six random parameter sets (\texttt{s1\_coil\_magnet.py}).

\paragraph{Numerical verification.} For the electrostatic transducer (S6), the optimal residual computed directly from the covariance of all noise sources agrees with Eq.~(3), with $T_j = T + T_i$ and $T_{n,j} = S_v|1+i\Omega RC|^2/(4\kB R)$, to a relative error below $10^{-6}$ for $R = 10^3$--$10^8~\Omega$ and $\Omega RC$ up to $6$ (\texttt{s1\_parallel\_temperature.py}).

\section*{S2. Conditioned fluctuation theorem}
\addcontentsline{toc}{section}{S2. Conditioned fluctuation theorem}

We show that, for a viscously damped oscillator with a single recorded Gaussian channel, the conditional spectrum of Eq.~(3) implies the conditioned fluctuation theorem, Eq.~(5), and that, conversely, the theorem required for arbitrary $\Fex$ fixes the conditional spectrum to Eq.~(3).

\paragraph{Setting.} A viscously damped oscillator, $m\ddot{x} + \gamma\dot{x} + kx = \Fex + \Fth$, with white $\Fth$ at temperature $T$, and a record $Y = M\ast\Fth + n$ with a linear sensor response $M$ and independent Gaussian noise $n$. We work on a periodic grid of $N$ samples (circulant operators), for which all statements below are exact; for a finite nonperiodic window the difference is a boundary term of order unity, while the bulk terms grow with the duration $\tau$.

\paragraph{Conditioning.} Given $Y$, $\Fth = \hat{F} + r$ with $\hat{F} = \langle \Fth\rangle_Y$ (conditional mean, noncausal Wiener filter~\cite{Wiener1949}) and $r$ independent of $Y$. The conditioned oscillator is driven by the known force $\mathcal{F} = \Fex + \hat{F}$ and by $r$. These follow from the Schur complement, Eq.~\eqref{eq:schur}, applied at each frequency to $\Fth$ instead of $x$. Since $n$ is independent of $\Fth$, $S_{FY} = \langle\tilde{F}_{\mathrm{th}}\tilde{Y}^*\rangle = \tilde{M}^* S_F$ and $S_{YY} = |\tilde{M}|^2 S_F + S_n$, so that
\begin{equation}
  \hat{F}(t) = \int \psi(t-s)\,Y(s)\,\dd s, \qquad
  \tilde{\psi} = \frac{S_{FY}}{S_{YY}} = \frac{\tilde{M}^*\,S_F}{|\tilde{M}|^2 S_F + S_n},
  \label{eq:wiener}
\end{equation}
\begin{equation*}
  S_r = S_F - \frac{|S_{FY}|^2}{S_{YY}} = \frac{S_F\,S_n}{|\tilde{M}|^2 S_F + S_n} = S_F\bigl(1 - |C|^2\bigr) \equiv S_F\,e^{-\iota},
  \qquad |C|^2 = \frac{|\tilde{M}|^2 S_F}{|\tilde{M}|^2 S_F + S_n}.
\end{equation*}
The gain $\tilde{\psi}$ is that of the Schur complement (orthogonality principle); for Gaussian statistics it gives the conditional mean.

\paragraph{Backward process.} In the conditioned ensemble, the record enters the oscillator only through the known drive $\hat{F}$, so that the record plays the role of a protocol. In a fluctuation theorem of the Crooks type~\cite{Crooks1999}, the protocol of the backward process is the time reverse of the forward one. The backward process must therefore be chosen such that the drive built from the reversed record $\bar{Y}(t) = Y(\tau - t)$ is the time reverse of $\hat{F}$. Two choices of the backward process differ in this respect.

(A) The dual process: the joint system (oscillator, bath, sensor) is time reversed, so that the reversed record is generated by the reversed sensor $\bar{M}(t) = M(-t)$ (anti-causal for a causal sensor), $\tilde{\bar{M}} = \tilde{M}^*$. By Eq.~\eqref{eq:wiener}, $\bar{\psi}(t) = \psi(-t)$, and
\begin{equation*}
  \hat{\bar{F}}(t) = \int \bar{\psi}(t-s)\,\bar{Y}(s)\,\dd s = \int \psi(s-t)\,Y(\tau-s)\,\dd s = \int \psi(\tau-t-s')\,Y(s')\,\dd s' = \hat{F}(\tau - t).
\end{equation*}
The drive is exactly time reversed.

(B) The same apparatus run under the reversed protocol: the reversed record is generated by the same causal sensor $M$, so $\psi$ is unchanged and
\begin{equation*}
  \hat{F}_B(t) = \int \psi(t-s)\,Y(\tau-s)\,\dd s = \int \psi\bigl(-(\tau-t-s')\bigr)\,Y(s')\,\dd s' \neq \hat{F}(\tau-t)
\end{equation*}
unless $\psi$ is even, i.e., $\tilde{\psi}$ is real. For a sensor with a real response (no phase, and hence no delay), $\tilde{\psi}$ is real and A and B coincide.

The residual $r$, with the spectrum $S_F e^{-\iota(\Omega)}$, depends only on $|\tilde{M}|^2$ and is even in $\Omega$. It is therefore the same for both choices, a stationary Gaussian force that is characterized by the frequency-dependent effective temperature $T e^{-\iota(\Omega)}$ and invariant under time reversal. Note that this effective temperature describes the conditioned ensemble; the physical bath remains at $T$. The dual process (A) thus reverses the drive through the record, and its difference from (B) originates in the time direction of the sensor (its phase), not in thermodynamics. The integral theorem below requires only a normalized backward path measure, not an experimental realization of the dual process, and its exponent $\beta W_\iota$ is computed from forward quantities.

\paragraph{Path-probability ratio.} With $Y$ fixed,
\begin{equation*}
  L(\Omega)\,\tilde{x}(\Omega) = \tilde{\mathcal{F}}(\Omega) + \tilde{r}(\Omega), \qquad L(\Omega) = k - m\Omega^2 + i\gamma\Omega,
\end{equation*}
where $r$ is Gaussian with the two-sided spectrum $S_r^{(2)}(\Omega) = 2\kB\Teff(\Omega)\gamma$, $\Teff(\Omega) = T e^{-\iota(\Omega)}$ (the one-sided spectrum is $S_r = 4\kB\Teff\gamma = S_F e^{-\iota}$). On the periodic grid the map $r\mapsto x$ is linear with a path-independent Jacobian, so that
\begin{equation*}
  -\ln P[x|Y] = \frac12\int_{-\infty}^{\infty}\frac{\dd\Omega}{2\pi}\,\frac{|L\tilde{x} - \tilde{\mathcal{F}}|^2}{S_r^{(2)}} + \mathrm{const}.
\end{equation*}
In the dual process, $\tilde{\bar{x}} = \tilde{x}^*$ on the periodic grid, and the drive is reversed, $\tilde{\bar{\mathcal{F}}} = \tilde{\mathcal{F}}^*$, since $\Fex$ follows the reversed protocol and $\hat{F}$ is reversed by the argument above. $L$ and $S_r^{(2)}$ are unchanged, since $\Teff$ is even in $\Omega$. Hence
\begin{equation*}
  -\ln \bar{P}[\bar{x}|\bar{Y}] = \frac12\int\frac{\dd\Omega}{2\pi}\,\frac{|L\tilde{x}^* - \tilde{\mathcal{F}}^*|^2}{S_r^{(2)}} + \mathrm{const}
  = \frac12\int\frac{\dd\Omega}{2\pi}\,\frac{|L^*\tilde{x} - \tilde{\mathcal{F}}|^2}{S_r^{(2)}} + \mathrm{const},
\end{equation*}
with the same constant. Writing $L = A + i\gamma\Omega$ with $A = k - m\Omega^2$ and $z = A\tilde{x} - \tilde{\mathcal{F}}$,
\begin{equation*}
  |z - i\gamma\Omega\tilde{x}|^2 - |z + i\gamma\Omega\tilde{x}|^2 = -4\gamma\Omega\,\mathrm{Re}\bigl(i z^*\tilde{x}\bigr) = 4\gamma\,\mathrm{Re}\bigl(\tilde{\mathcal{F}}^*\, i\Omega\,\tilde{x}\bigr),
\end{equation*}
since $i A|\tilde{x}|^2$ is purely imaginary. Therefore
\begin{equation}
  \ln\frac{P[x|Y]}{\bar{P}[\bar{x}|\bar{Y}]}
  = \int\frac{\dd\Omega}{2\pi}\,\frac{2\gamma}{S_r^{(2)}}\,\mathrm{Re}\bigl(\tilde{\mathcal{F}}^* i\Omega\tilde{x}\bigr)
  = \int\frac{\dd\Omega}{2\pi}\,\frac{\tilde{\mathcal{F}}^*\, i\Omega\,\tilde{x}}{\kB\Teff(\Omega)}
  = \beta W_\iota ,
  \label{eq:pathratio}
\end{equation}
where the real part can be dropped because the imaginary part of the integrand is odd in $\Omega$. The conditional dynamics thus have the original damping coefficient $\gamma$, are driven by the protocol $\mathcal{F}$, and have a residual force whose spectrum is characterized by the frequency-dependent effective temperature $\Teff(\Omega)$. Only the damping term $i\gamma\Omega\tilde{x}$ changes sign under time reversal, and its cross term with $\mathcal{F}$ survives with the weight $1/\kB\Teff$ at each frequency. Without a record ($\iota\to 0$, $\hat{F}\to 0$), $\Teff = T$ and $\mathcal{F} = \Fex$, and Parseval's theorem gives $\beta W = \beta\int\Fex\dot{x}\,\dd t$, the ordinary Crooks relation.

\paragraph{Bayes decomposition.} The stochastic mutual information and Bayes' theorem give
\begin{equation*}
  i[x;Y] \equiv \ln\frac{P[Y|x]}{P[Y]} = \ln\frac{P[x,Y]}{P[x]\,P[Y]} = \ln\frac{P[x|Y]}{P[x]},
  \qquad\text{i.e.,}\qquad \ln P[x|Y] = \ln P[x] + i[x;Y].
\end{equation*}
In the dual process likewise $\ln\bar{P}[\bar{x}|\bar{Y}] = \ln\bar{P}[\bar{x}] + \bar{\imath}[\bar{x};\bar{Y}]$, with $\bar{\imath}[\bar{x};\bar{Y}] \equiv \ln\bar{P}[\bar{Y}|\bar{x}]/\bar{P}[\bar{Y}]$. The difference is
\begin{equation}
  \ln\frac{P[x|Y]}{\bar{P}[\bar{x}|\bar{Y}]} = \ln\frac{P[x]}{\bar{P}[\bar{x}]} + i[x;Y] - \bar{\imath}[\bar{x};\bar{Y}] = \beta W + \Delta i .
  \label{eq:bayes}
\end{equation}
The first term is the ratio of path probabilities of the oscillator without the record; the bath is at $T$, so the Crooks relation gives $\beta W$ with $W = \int\Fex\dot{x}\,\dd t$. Equating Eqs.~\eqref{eq:pathratio} and \eqref{eq:bayes} gives $\Delta i = \beta(W_\iota - W)$. The physical work $W$ and the dissipation are not changed by the record; the effect of conditioning appears entirely in the mutual-information term $\Delta i$, which includes both the work done by $\hat{F}$, counted as a known drive, and the weight $T/\Teff = e^{\iota}$.

\paragraph{Integral theorem and second order.} By Eq.~\eqref{eq:pathratio}, $e^{-\beta W_\iota} = \bar{P}[\bar{x}|\bar{Y}]/P[x|Y]$, so that
\begin{equation*}
  \left\langle e^{-\beta W_\iota}\right\rangle_{x|Y}
  = \int\mathcal{D}x\;P[x|Y]\,\frac{\bar{P}[\bar{x}|\bar{Y}]}{P[x|Y]}
  = \int\mathcal{D}x\;\bar{P}[\bar{x}|\bar{Y}]
  = \int\mathcal{D}\bar{x}\;\bar{P}[\bar{x}|\bar{Y}]
  = 1 .
\end{equation*}
The third equality holds because time reversal $x\mapsto\bar{x}$ is a permutation of the path variables (unit Jacobian). The last uses only the normalization of the backward measure for each $\bar{Y}$, so the dual process need not be realized; averaging over $Y$ also gives unity. As in the Jarzynski equality~\cite{Jarzynski1997}, the exponent $\beta W_\iota$ contains only forward quantities: $x$, $\Fex$, $\hat{F}$ built from $Y$, and $\iota$. At fixed $Y$, $W_\iota$ is Gaussian. Using $\langle e^{-X}\rangle=e^{-\mu+\sigma^2/2}$ for a Gaussian variable $X$ with mean $\mu$ and variance $\sigma^2$, the theorem is equivalent to $\langle W_\iota\rangle_{x|Y}=\beta\,\mathrm{Var}_{x|Y}(W_\iota)/2$. All averages and variances in the following calculation are conditional on $Y$.

To compute the mean and the variance, let $w(\Omega) \equiv T/\Teff(\Omega) = e^{\iota(\Omega)}$ and $L = A + i\gamma\Omega$ as above, and leave the two-sided residual spectrum unspecified, $\langle\tilde{r}(\Omega)\tilde{r}^*(\Omega')\rangle = 2\pi\delta(\Omega - \Omega')\,S_r^{(2)}(\Omega)$. With $\beta W_\iota = \beta\int(\dd\Omega/2\pi)\,w\,\tilde{\mathcal{F}}^*\,i\Omega\,\tilde{x}$ and $\tilde{x} = (\tilde{\mathcal{F}} + \tilde{r})/L$, the mean follows from $\langle\tilde{x}\rangle = \tilde{\mathcal{F}}/L$ and
\begin{equation*}
  \frac{i\Omega}{L} = \frac{i\Omega L^*}{|L|^2} = \frac{\gamma\Omega^2}{|L|^2} + i\,\frac{A\Omega}{|L|^2}.
\end{equation*}
The imaginary part is odd in $\Omega$ while $w$ and $|\tilde{\mathcal{F}}|^2$ are even, so it integrates to zero, reflecting that the conservative spring and inertia do no net work. Hence
\begin{equation*}
  \beta\langle W_\iota\rangle = \beta\int\frac{\dd\Omega}{2\pi}\,w\,|\tilde{\mathcal{F}}|^2\,\frac{\gamma\Omega^2}{|L|^2}.
\end{equation*}
The fluctuation comes from $r$ alone, $\delta(\beta W_\iota) = \beta\int(\dd\Omega/2\pi)\,w\,\tilde{\mathcal{F}}^*(i\Omega/L)\,\tilde{r}$, which is real, so that
\begin{equation*}
  \beta^2\,\mathrm{Var}(W_\iota)
  = \beta^2\!\int\!\!\int\frac{\dd\Omega\,\dd\Omega'}{(2\pi)^2}\,w\,w'\,\tilde{\mathcal{F}}^*\tilde{\mathcal{F}}'\,\frac{i\Omega}{L}\,\frac{(-i\Omega')}{L'^*}\,\langle\tilde{r}\,\tilde{r}'^*\rangle
  = \beta^2\int\frac{\dd\Omega}{2\pi}\,w^2\,|\tilde{\mathcal{F}}|^2\,\frac{\Omega^2}{|L|^2}\,S_r^{(2)} .
\end{equation*}
The mean is linear in $w$ and the variance quadratic, and only the variance contains $S_r^{(2)}$.

Inserting the mean and the variance into $\beta\langle W_\iota\rangle = \tfrac12\beta^2\mathrm{Var}(W_\iota)$ gives
\begin{equation*}
  \int\frac{\dd\Omega}{2\pi}\,|\tilde{\mathcal{F}}|^2\,\frac{\Omega^2}{|L|^2}\left[\beta w\gamma - \tfrac12\beta^2 w^2 S_r^{(2)}\right] = 0 .
\end{equation*}
In $\mathcal{F} = \Fex + \hat{F}$, $\hat{F}$ is fixed by $Y$ but $\Fex$ is arbitrary. Replacing $\Fex$ by $\lambda\Fex$ and taking the order $\lambda^2$ for a drive concentrated around one frequency, the bracket must vanish at every frequency:
\begin{equation*}
  S_r^{(2)} = \frac{2\gamma}{\beta w} = 2\kB T e^{-\iota}\gamma = 2\kB\Teff\gamma, \qquad
  S_{x|Y} = \frac{2\,S_r^{(2)}}{|L|^2} = \frac{4\kB T\gamma}{|L|^2}\,e^{-\iota} = e^{-\iota}\,\Sx ,
\end{equation*}
which is Eq.~(3) for a single channel (one-sided $S_{x|Y}$). For $\iota = 0$ this is Eq.~(1), with the dissipated power $\mathcal{P} = \tfrac12\gamma\Omega^2F_0^2/|L|^2$.

Equations~\eqref{eq:pathratio} and \eqref{eq:bayes}, which use $S_r^{(2)} = 2\kB\Teff\gamma$, establish the fluctuation theorem from the conditional spectrum. Conversely, imposing the second-order relation for arbitrary $\Fex$ uniquely determines the residual spectrum, $S_r^{(2)} = 2\kB\Teff\gamma$. For this model, the fluctuation theorem for $W_\iota$ and Eq.~(3) are therefore equivalent.

\paragraph{Numerical verification.} Exact Gaussian path probabilities on a periodic grid (\texttt{s2\_conditioned\_ft.py}) reproduce Eqs.~\eqref{eq:pathratio} and \eqref{eq:bayes} to machine precision for a sensor without phase and for a low-pass sensor with delay. For the latter, the backward process (B) gives, for an informative record, a log path-probability ratio of 317.9 instead of $\beta W_\iota = 173.8$, and thus does not satisfy Eq.~\eqref{eq:pathratio}. Sampling the conditioned ensemble ($4\times10^4$ trajectories for the informative record and $4\times10^5$ for the weak record) confirms the integral theorem within its statistical error for a weak record ($1.002\pm0.007$ and $0.998\pm0.003$ for the two sensors), and the second-order relation and the conditional spectrum within $1.2\%$ for both weak and informative records.

\section*{S3. Offline bound}
\addcontentsline{toc}{section}{S3. Offline bound}

\paragraph{Setting.} Let $\mathbf{F}\in\mathbb{R}^N$ be the samples of the thermal force in a window, Gaussian with covariance $K_F$, $\mathbf{Y}$ any record (any joint distribution with $\mathbf{F}$), $\mathbf{F}_{\mathrm{est}} = \phi(\mathbf{Y})$ any estimate, and $K_r = \mathrm{Cov}(\mathbf{r})$ the covariance matrix of $\mathbf{r} = \mathbf{F} - \mathbf{F}_{\mathrm{est}}$. Only $\mathbf{F}$ is assumed Gaussian, as is the thermal force of a linear dissipative system; the record, which may be nonlinear or quantized, and the estimate are arbitrary. Since $H$ is linear and invertible, the ratio of determinants below is the same for the displacement residual $H\mathbf{r}$.
\begin{prop}\label{prop:offline}
$\displaystyle \frac12 \ln\frac{\det K_r}{\det K_F} \ge -I(\mathbf{F};\mathbf{Y})$.
\end{prop}
\begin{proof}
\begin{equation*}
I(\mathbf{F};\mathbf{Y}) \overset{\mathrm{(i)}}{\ge} I(\mathbf{F};\mathbf{F}_{\mathrm{est}}) = h(\mathbf{F}) - h(\mathbf{r}|\mathbf{F}_{\mathrm{est}}) \overset{\mathrm{(ii)}}{\ge} h(\mathbf{F}) - h(\mathbf{r}) \overset{\mathrm{(iii)}}{\ge} h(\mathbf{F}) - \tfrac12\ln\det(2\pi e K_r),
\end{equation*}
by (i) data processing, (ii) conditioning, which does not increase entropy, and (iii) the maximum entropy of a Gaussian at fixed covariance; the equality in the middle is translation invariance, $h(\mathbf{F}|\mathbf{F}_{\mathrm{est}}) = h(\mathbf{r}|\mathbf{F}_{\mathrm{est}})$. With $h(\mathbf{F}) = \frac12\ln\det(2\pi e K_F)$, the proposition follows.
\end{proof}

\paragraph{Equality.} Equality holds if and only if all three steps are tight: (i) $\mathbf{F}_{\mathrm{est}}$ is a sufficient statistic of $\mathbf{Y}$ for $\mathbf{F}$, $I(\mathbf{F};\mathbf{Y}) = I(\mathbf{F};\mathbf{F}_{\mathrm{est}})$; (ii) the residual $\mathbf{r}$ is independent of $\mathbf{F}_{\mathrm{est}}$; and (iii) $\mathbf{r}$ is Gaussian. Since $\mathbf{F} = \mathbf{F}_{\mathrm{est}} + \mathbf{r}$ is Gaussian, Cram\'er's decomposition theorem~\cite{Cramer1936} then makes $\mathbf{F}_{\mathrm{est}}$ Gaussian as well, so that equality requires $(\mathbf{F},\mathbf{F}_{\mathrm{est}})$, but not $(\mathbf{F},\mathbf{Y})$, to be jointly Gaussian. A jointly Gaussian record with $\mathbf{F}_{\mathrm{est}} = \langle\mathbf{F}|\mathbf{Y}\rangle$ attains equality, and so does any invertible, possibly nonlinear, transformation of such a record. A quantized record cannot attain equality unless it carries no information, since an estimate from such a record takes finitely many values and cannot be Gaussian.

\paragraph{Rate form.} We assume that $(F, Y)$ are jointly stationary and that the estimate is time invariant, so that the residual is stationary and $\Idot = \lim I/\tau$ exists~\cite{Pinsker1964}. For a stationary sequence sampled at $\Delta t$ with discrete-time spectral density $S_d(\omega) = \sum_k c_k e^{-i\omega k}$, where $c_k$ is the autocovariance, Szeg\H{o}'s theorem~\cite{Gray2006} gives
\begin{equation}
  \lim_{N\to\infty}\frac1N\ln\det K_N = \frac{1}{2\pi}\int_{-\pi}^{\pi}\ln S_d(\omega)\,\dd\omega .
\end{equation}
For a process band-limited to the Nyquist frequency $f_{\mathrm{N}} = 1/(2\Delta t)$, $S_d(\omega) = S^{(2)}(f)/\Delta t$ with $\omega = 2\pi f\Delta t$ and $S^{(2)}$ the two-sided spectrum, so that per unit time $\frac{1}{N\Delta t}\cdot\frac12\ln(\det K_r/\det K_F) \to \frac12\int_{-f_{\mathrm{N}}}^{f_{\mathrm{N}}}\ln(S^{(2)}_r/S^{(2)}_F)\,\dd f = \int_0^{f_{\mathrm{N}}}\ln(S_r/S_F)\,\dd f$ for one-sided spectra. With $\tau = N\Delta t$, this is Eq.~(6); $|H|^2$ cancels in the ratio, so that $S_{\mathrm{res}}/\Sx = S_r/S_F$. Over a finite band $\mathcal{B}$, the same steps give $\int_{\mathcal{B}}\ln(S_{\mathrm{res}}/\Sx)\,\dd f \ge -\Idot_{\mathcal{B}}$, which avoids convergence questions at very low and high frequencies. Szeg\H{o}'s theorem requires $\int\ln S_r\,\dd f > -\infty$. If the residual vanishes on a band of positive measure, the left-hand side of Eq.~(6) diverges, and the bound requires an infinite information rate; the finite-band form then applies to bands on which the residual does not vanish.

\paragraph{Information density.} For jointly Gaussian stationary $(F, Y)$, the same counting gives $\Idot = \int_0^\infty\iota_{\mathrm{tot}}\,\dd f$ with $\iota_{\mathrm{tot}} = -\ln(1-|C|^2)$ per complex mode. Each positive-frequency bin of width $1/\tau$ holds one complex Fourier amplitude, i.e., two real degrees of freedom whose squared canonical correlations with the record both equal $|C|^2$, each contributing $-\frac12\ln(1-|C|^2)$. Here $|C|^2$ is the multiple coherence between $F$ and all records. For several channels with one record each, the ratio of Eqs.~(3) and (1) gives $e^{-\iota_{\mathrm{tot}}} = \sum_j T_j e^{-\iota_j} \mathcal{P}_j / \sum_j T_j \mathcal{P}_j$, a weighted mean of the $e^{-\iota_j}$ rather than $e^{-\sum_j\iota_j}$. Since Eq.~(3) gives $S_{\mathrm{res}}/\Sx = e^{-\iota_{\mathrm{tot}}}$ at each frequency, Eq.~(6) is then an equality.

\paragraph{Remarks.} Since $\mathrm{Cov}(\mathbf{r}) \preceq \langle\mathbf{r}\mathbf{r}^{\mathsf{T}}\rangle$, Proposition~\ref{prop:offline} also holds for the second-moment matrix of a biased estimate. The proof has the structure of the Shannon lower bound of rate-distortion theory~\cite{Cover2006}; here the reference is the FDT covariance $K_F$, so that the proposition bounds the reduction of thermal noise below the FDT. For a non-Gaussian $\mathbf{F}$, the same steps give $\frac12\ln(\det K_r/\det K_F) \ge -I(\mathbf{F};\mathbf{Y}) - J(\mathbf{F})$, where $J(\mathbf{F}) = h(\mathbf{F}_{\mathrm{G}}) - h(\mathbf{F}) \ge 0$ is the negentropy and $\mathbf{F}_{\mathrm{G}}$ is Gaussian with the covariance $K_F$; $J = 0$ for the thermal force of a linear dissipative system in equilibrium. For a nonstationary residual, Hadamard's inequality in the (unitary) Fourier basis, $\ln\det K_r \le \sum_k \ln(K_r)_{kk}$, shows that Proposition~\ref{prop:offline} also bounds the expected periodogram. The main text states the stationary case only.

\paragraph{Numerical verification.} For a white force and memoryless 1-bit and 2-bit quantized sensors with noise standard deviations 0.1--1 (computed by exact per-sample integration), the bound holds with gaps of $0.002$--$0.19$ nats, strictly positive as required by the equality condition; an analog Gaussian sensor saturates it (\texttt{s3\_offline\_bound.py}).

\section*{S4. Real-time bound and causal ordering}
\addcontentsline{toc}{section}{S4. Real-time bound and causal ordering}

\paragraph{Ordering.} We use discrete time steps $t = 1,\dots,N$. Within step $t$: (i) the thermal force $F_t$ is realized; (ii) the record $Y_t$ is produced, possibly depending on $F^t$, $x^t$, $u^{t-1}$ and its own noise; (iii) the control $u_t = g_t(Y^t)$ is applied and acts together with $F_t$. Variant (iii$'$): $u_t = g_t(Y^{t-1})$ (strictly causal, one step of loop delay). The zero-delay case (iii) is the limit of a vanishing loop delay.

\paragraph{Signal referral.} If the record depends on $x$, feedback changes the response to the signal. For a linear loop, $x = H(\Fex + F + u)$ with $u = K(c_F F + c_x x + n)$, the signal-referred residual is $(1+Kc_F)F + Kn$, independent of the motion feedback $c_x$, so that only the part $c_F F + n$ of the record, which contains no signal, matters. The bound below applies to this residual, $e = F + u_F$, with $u_F$ the part of $u$ driven by $F$ and $n$.

\begin{prop}\label{prop:fb}
Under (iii), $\frac12\ln(\det K_e/\det K_F) \ge -I(Y^N\!\to\!F^N)$ with $I(Y^N\!\to\!F^N) = \sum_t I(Y^t;F_t\,|\,F^{t-1})$. Under (iii$'$), $Y^t$ is replaced by $Y^{t-1}$.
\end{prop}
\begin{proof}
$h(e^N) = \sum_t h(e_t|e^{t-1}) \ge \sum_t h(e_t|e^{t-1},Y^t)$. Given $Y^t$, the controls $u^t$ are fixed, since $u_s = g_s(Y^s)$ with $Y^s\subseteq Y^t$ for $s\le t$, so $(e^{t-1},Y^t)\leftrightarrow(F^{t-1},Y^t)$ and $h(e_t|e^{t-1},Y^t) = h(F_t|F^{t-1},Y^t) = h(F_t|F^{t-1}) - I(Y^t;F_t|F^{t-1})$. Summing and using the Gaussian bounds of S3 completes the proof.
\end{proof}
The rate form, Eq.~(7), follows by taking $N\to\infty$ at fixed $\Delta t$ first and then $\Delta t\to0$ at fixed bandwidth; for the continuous-time definition of directed information through time partitions and its relation to causal estimation, see Ref.~\cite{Weissman2013}. By the conservation law of directed information~\cite{Massey2005}, $I(F^N;Y^N) = I(Y^N\!\to\!F^N) + \sum_t I(F^{t-1};Y_t|Y^{t-1})$, where the second term is the information that arrives after the force has acted.

\paragraph{Numerical verification.} Table~\ref{tab:s4} compares the bounds with the optimal offline estimate and with real-time controllers for a white force and the sensor $Y_t = aF_t + bF_{t-1} + n_t$ (\texttt{s4\_realtime\_bound.py}).

\begin{table}[tb]
\caption{Reduction $-\frac{1}{2N}\ln(\det K_e/\det K_F)$ of the residual, in nats per sample, for a white force of unit variance and the sensor $Y_t = aF_t + bF_{t-1} + n_t$ with sensor-noise variance $\sigma_n^2 = 0.2$. The information columns give mutual information $I(F^N;Y^N)/N$ and directed information $I(Y^N\!\to\!F^N)/N$ in the stationary limit. Offline: optimal estimate from the whole record. Feedback: causal minimum-mean-square-error (MMSE) estimate from the record, and the best causal filter of the record of the form $K(z) = k/(1+cz^{-1})$ with $|c|\le 0.999$ (coloring). A controller that also knows the past force attains the directed information in all four cases.}
\label{tab:s4}
\centering
\begin{tabular}{cccccc}
\toprule
$(a,b)$ & $I(F^N;Y^N)/N$ & offline & $I(Y^N\!\to\!F^N)/N$ & feedback, MMSE & feedback, coloring\\
\midrule
(1,0) & 0.896 & 0.896 & 0.896 & 0.896 & 0.896\\
(1,1) & 1.027 & 1.027 & 0.896 & 0.778 & 0.896\\
(0.3,1) & 0.903 & 0.903 & 0.1858 & 0.069 & 0.1856\\
(0,1) & 0.896 & 0.896 & 0 & 0 & 0\\
\bottomrule
\end{tabular}
\end{table}

The MMSE estimate minimizes the arithmetic mean of the residual spectrum, whereas Eq.~(7) bounds its geometric mean; as a result, the MMSE estimate falls short of the bound when part of the information arrives late. A filter of the record alone can do better by coloring the residual. With $k = a/(a^2+\sigma_n^2)$, the control $u_t = -k(Y_t + b\,u_{t-1})$ uses its own previous output in place of the past force, so that the residual obeys $e_t = \epsilon_t - kb\,e_{t-1}$ with $\epsilon_t = F_t - \langle F_t|F^{t-1},Y^t\rangle$. For $|kb|<1$, the geometric mean of the residual spectrum is then $\mathrm{Var}(\epsilon_t)$ and the bound is attained, at the cost of a residual variance larger than that of the MMSE estimate. For $(a,b) = (0.3,1)$, $|kb|>1$ and this loop is unstable; the best first-order filter comes within $2\times10^{-4}$ of the bound. A purely delayed sensor gives the full reduction offline and none in feedback [row (0,1)]. These examples use a white force; a colored force is partly predictable from late information, and the comparison must then be applied to its innovations.

\section*{S5. Directed information of the artificial cold resistor}
\addcontentsline{toc}{section}{S5. Directed information of the artificial cold resistor}

\begin{figure}[t]
\centering
\includegraphics[width=\textwidth]{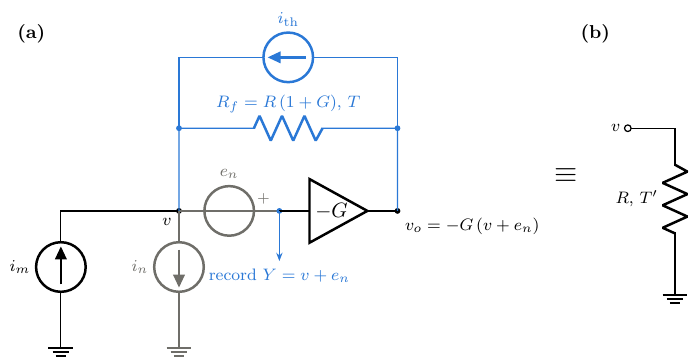}
\caption{Artificial cold resistor. (a) Inverting amplifier of gain $G$ with the feedback resistor $R_f = R(1+G)$ at temperature $T$ and its Johnson current $i_{\mathrm{th}}$ (blue, as the channel in Fig.~1(b) of the main text), the amplifier noise $e_n$ and $i_n$ (gray), and an external current $i_m$. The arrows follow the signs of Kirchhoff's law in the text; the amplifier sees $v + e_n$. (b) Seen from the node $v$, the circuit is the same impedance $R$, with only its noise temperature changed to $T'$ of Eq.~(\ref{eq:Tprime}).}
\label{fig:coldres}
\end{figure}

\paragraph{Circuit.} Figure~\ref{fig:coldres}(a) shows an inverting amplifier of gain $G$, input voltage noise $e_n$ ($S_v$) and current noise $i_n$ ($S_i$), with a feedback resistor $R_f = R(1+G)$ at temperature $T$ (Johnson current $i_{\mathrm{th}}$, $S_{i_{\mathrm{th}}} = 4\kB T/R_f$) between its output $v_o = -G(v + e_n)$ and the input node $v$. Kirchhoff's law at the node with an external current $i_m$,
$(v_o - v)/R_f + i_{\mathrm{th}} - i_n + i_m = 0$, gives
\begin{equation}
  v = R\,(i_m + i_{\mathrm{th}} - i_n) - \frac{G}{1+G}\,e_n ,
\end{equation}
i.e., the impedance $R$ with the open-circuit noise temperature [Fig.~\ref{fig:coldres}(b)]
\begin{equation}\label{eq:Tprime}
  T' = \frac{T}{1+G} + T_v\left(\frac{G}{1+G}\right)^2 + T_i,\qquad T_v = \frac{S_v}{4\kB R},\; T_i = \frac{RS_i}{4\kB},
\end{equation}
which is Eq.~(10). It is Eq.~(6) of Ref.~\cite{Oide1978} rewritten with the presented impedance $R$; that reference denotes the feedback resistor by $R$ and the presented impedance by $R'$.
Expressed with the effective resistance, this agrees with the result of Song and Kish~\cite{Song2021}.

\paragraph{Information bound for real-time operation.} We consider the electrical port only and omit the motion current, since the motion feedback does not change the signal-referred residual (S4). With the force $\kappa v$ on the test mass, the open-loop disturbance, defined with the amplifier output grounded, is $F_d = \kappa R_f(i_{\mathrm{th}} - i_n)$, the record is $Y = v + e_n$, and the control is $u = -\kappa G Y$, so that $F_d + u = \kappa v$. The record is instantaneous, so the directed and mutual information coincide, $\ln(1+\mathrm{SNR})$ per mode with $\mathrm{SNR} = S_{F_d}/(\kappa^2 S_v)$, and Proposition~\ref{prop:fb} gives the floor $S_{F_d}/(1+\mathrm{SNR})$ for the residual. Table~\ref{tab:s5} compares this floor with the noise temperature achieved by the cold resistor (Monte Carlo and closed forms agree; \texttt{s5\_cold\_resistor\_di.py}).
\begin{table}[tb]
\caption{Noise temperature $T'$ achieved by the artificial cold resistor, Eq.~(10), and the floor set by the directed information (DI), both expressed as temperatures at the impedance $R$, for the amplifier of Ref.~\cite{Oide1978}, $T = 290$~K, and $R_{\mathrm{opt}} = (S_v/S_i)^{1/2}$. Ratio: achieved $T'$ divided by the DI floor. The last column is the directed information per mode.}
\label{tab:s5}
\centering
\begin{tabular}{cccccc}
\toprule
$R/R_{\mathrm{opt}}$ & $G$ & achieved $T'$ (K) & DI floor (K) & ratio & DI per mode (nats)\\
\midrule
1 & 410 & 0.798 & 0.0462 & 17.3 & 14.8\\
1 & $10^6$ & 0.0926 & 0.0462 & 2.01 & 27.6\\
10 & 410 & 1.17 & 0.00462 & 254 & 17.6\\
10 & $10^6$ & 0.467 & 0.00462 & 101 & 32.2\\
100 & 410 & 5.32 & 0.000462 & $1.2\times10^4$ & 21.4\\
100 & $10^6$ & 4.62 & 0.000462 & $1.0\times10^4$ & 36.8\\
\bottomrule
\end{tabular}
\end{table}
Here $G = 410$ is the gain of Ref.~\cite{Oide1978}, and $G = 10^6$ approximates the large-gain limit; the amplifier noise of that reference, $S_v = 5\times10^{-19}$~V$^2$/Hz and $S_i = 1.3\times10^{-29}$~A$^2$/Hz, is quoted above 200~Hz. For their cold resistor, $R = 2.1\times10^5~\Omega$ with $G = 410$ (a feedback resistor of about $10^8~\Omega$), Eq.~(10) gives $T' \approx 0.80$~K, whereas Ref.~\cite{Oide1978} reports $2.2$~K for its use with a 145-Hz resonator; the authors note that the $1/f$ noise of the input transistors raises $T'$ below 200~Hz, which accounts for the difference.

The gap between the two columns has a structural origin. The floor in Table~\ref{tab:s5} is essentially $T_v$. Since $\mathrm{SNR}\gg1$ (the directed information per mode in the table is 15--37 nats), $S_{F_d}/(1+\mathrm{SNR}) \approx \kappa^2 S_v$, which corresponds to the resistor $R$ at the temperature $T_v$. This is the same floor as for offline use (S6), and the record is instantaneous, so the gap is not due to late information. For $G\to\infty$, the ratio of the two columns tends to $1 + T_i/T_v = 1 + (R/R_{\mathrm{opt}})^2$; the excess is the back-action term $T_i$.

The cold resistor can be viewed as a loop that cancels the fraction $g'$ of the disturbance $F_d$. The residual is then $(1-g')F_d - \kappa g' e_n$, and the optimal real-time gain would be $g' = \mathrm{SNR}/(1+\mathrm{SNR})$. Synthesizing the impedance $R$ with $R_f = R(1+G)$ instead fixes $g' = G/(1+G)$. Then $(1-g')F_d = F_d/(1+G) = \kappa R(i_{\mathrm{th}} - i_n)$, whose two terms give $T/(1+G)$ and $T_i$, and the term $\kappa g' e_n$ gives $T_v[G/(1+G)]^2$, which reproduces Eq.~(\ref{eq:Tprime}) term by term. The back-action $i_n$, amplified by $R_f$ in $F_d$, is thus cancelled only down to $\kappa R i_n$.

At fixed $R$, no choice of the gain $G$ removes this term. An impedance $R$ means that the node voltage is $R$ times whatever current enters the node. The amplifier current noise $i_n$ enters the same node as the motion current that produces the damping, so the circuit cannot distinguish the two, and $T_i = RS_i/(4\kB)$ does not depend on $G$. If instead $R_f$ is fixed and $G$ is chosen freely, the disturbance $F_d = \kappa R_f(i_{\mathrm{th}} - i_n)$ is fixed, and $G$ sets only the cancellation. The force noise,
\begin{equation*}
  \kappa^2\left[\frac{4\kB T R_f + R_f^2 S_i}{(1+G)^2} + S_v\left(\frac{G}{1+G}\right)^2\right],
\end{equation*}
is minimized at $G = \mathrm{SNR} = S_{F_d}/(\kappa^2 S_v)$, where it equals $S_{F_d}/(1+\mathrm{SNR})$, the floor of Proposition~\ref{prop:fb}. The price is the impedance, which collapses to $R = R_f/(1+\mathrm{SNR})$. For $R_f = 10^8~\Omega$ and the amplifier of Ref.~\cite{Oide1978}, $\mathrm{SNR} \approx 3.5\times10^6$ and $R \approx 29~\Omega$, so that the damping nearly vanishes. A single loop therefore cannot set the damping and the cancellation independently. Offline reconstruction separates the two: the circuit sets the damping, and the subtraction removes its noise.

\section*{S6. Electrostatic transducer}
\addcontentsline{toc}{section}{S6. Electrostatic transducer}

\paragraph{Reconstruction.} The damping channel acts on the test mass only through the electrode voltage $v$. Its thermal force, the damping force from the motion current, and the back-action of the amplifier current noise $i_n$ are all contained in $\kappa v$; the current noise flows through $R$ and adds $R i_n$ to the numerator of Eq.~(8) of the main text, with $i_n$ counted positive into the electrode node. Let $H_0$ be the response excluding the electrostatic channel. Omitting for clarity the thermal forces of the other channels, $x=H_0(\Fex+\kappa v)$. The main readout gives $y_x = x + n_x$, and the amplifier, connected to the electrode, records $y_v = v + e_n$. Then
\begin{equation}
  H_0^{-1} y_x - \kappa y_v = (\Fex + \kappa v + H_0^{-1}n_x) - (\kappa v + \kappa e_n) = \Fex + H_0^{-1} n_x - \kappa e_n .
\end{equation}
The entire term $\kappa v$ cancels, so the result holds for any $R$, $C$, and $i_n$ within the linear model; only $\kappa$ and $H_0$ must be known (see Calibration). Two terms remain: the readout noise referred through $H_0$, and $\kappa e_n$, which gives $\kappa^2 S_v$. The test mass itself is still damped, with $H^{-1} = H_0^{-1} + i\Omega\gamma$ for $\Omega RC \ll 1$; the reconstruction refers the readout noise through $H_0^{-1} = H^{-1} - i\Omega\gamma$, i.e., it removes the damping from the signal response as well as its thermal noise.

\paragraph{Optimal estimate.} The thermal part of the electrode voltage, $(V_{\mathrm{th}} + R i_n)/(1 + i\Omega RC)$, is the channel variable $q$ of S1, with the dissipation coefficient $D = R/|1+i\Omega RC|^2$ and the spectrum $4\kB(T + T_i)D$. Expressing the record noise $e_n$ with the same $D$ gives $T_n = S_v/(4\kB D) = S_v|1+i\Omega RC|^2/(4\kB R)$. The optimal (Schur-complement) combination of $y_x$ and $y_v$ therefore follows Eq.~(3) with $T_j = T + T_i$ and $T_{n,j} = T_n$, as verified numerically in S1. In the limit $\Omega RC\ll1$ and neglecting main-readout noise, the ratio of the optimal damping-channel residual to that of the simple reconstruction is $(T+T_i)/(T+T_i+T_v)$. A full covariance calculation (\texttt{s6\_offline\_damping.py}) reproduces this ratio over the range of Fig.~2; the optimal residual is at most $13.7\%$ below the simple reconstruction, at the smallest resistance ($R/R_{\mathrm{opt}} = 10^{-3}$).

\paragraph{Calibration.} With errors $\delta\kappa$ and $\delta(H_0^{-1})$, the reconstruction leaks $(\delta\kappa/\kappa)\,\kappa v$ and $\delta(H_0^{-1})\,x$. The first contains the full thermal force of the channel; keeping its leakage below $\kappa^2 S_v$ requires
\begin{equation}
  \frac{|\delta\kappa|}{\kappa} \lesssim \left(\frac{\kappa^2 S_v}{S_F}\right)^{1/2} = \left(\frac{T_v}{T}\right)^{1/2},
\end{equation}
about $1.2\%$ at $R = 2.1\times10^5~\Omega$ and $5.6\times10^{-4}$ at $R = 10^8~\Omega$. An error in $H_0^{-1}$ leaks the total force on the test mass and also miscalibrates the signal; the requirement is of the same order. Drifts of $V_0$ (since $\kappa\propto V_0$) over the analysis time and the dependence of $\dd C/\dd x$ on $x$ enter as time-dependent $\delta\kappa$.

\section*{S7. Optical loss}
\addcontentsline{toc}{section}{S7. Optical loss}

The limit of Miao, Smith, and Evans~\cite{Miao2019}, their Eq.~(3), follows from the quantum Cram\'er--Rao bound for the field leaving the readout port, their Eq.~(15), with the loss ports unobserved. To first order, each optical loss $\epsilon_i$ adds a term proportional to $\epsilon_i$, because the vacuum fluctuations entering through that loss reach the readout. Their Appendix~B derives the arm-loss term from an optical FDT, with the loss port acting as a zero-temperature bath, so that the setting of the main text applies. Here we show how the term changes when the light leaving a loss port is recorded.

Consider one sideband frequency in a tuned configuration. The readout quadrature is $b_2 = \sqrt{1-\epsilon}\,a_2 + \sqrt{\epsilon}\,n_2$, where $a_2$ carries the signal with noise variance $V$ and $n_2$ is the bath quadrature with variance $\nu = 2\bar{n}+1$ ($\nu = 1$ for vacuum). The loss port carries $c_2 = -\sqrt{\epsilon}\,a_2 + \sqrt{1-\epsilon}\,n_2$, which a detector of efficiency $\eta$ records. Combining $b_2$ and $c_2$ optimally gives the signal-referred noise
\begin{equation}
  \sigma^2 = V + \frac{\epsilon \nu(1-\eta)}{\eta \nu + (1-\eta)(1-\epsilon)} \simeq V + \epsilon \nu e^{-\iota},\qquad e^{-\iota} = \frac{1-\eta}{1-\eta+\eta \nu},
\end{equation}
to first order in $\epsilon$ (\texttt{s7\_optical\_loss.py}). This is Eq.~(4) of the main text, $e^{-\iota} = T_n/(T+T_n)$, with $T \to \nu$ and $T_n \to (1-\eta)/\eta$; the detected loss port acts as a channel-specific record, and its information weights the loss. For vacuum, $e^{-\iota} = 1-\eta$, so that the contribution of a loss $\epsilon_i$ to the limit becomes $\epsilon_i(1-\eta_i)$ and vanishes for $\eta_i = 1$. The reduction applies only to losses whose output light can be collected, such as a pick-off beam; it does not apply to scattering, absorption, or the quantum inefficiency of the readout photodetector, which is part of $\epsilon_{\mathrm{ext}}$ in Ref.~\cite{Miao2019}. The limit of Ref.~\cite{Miao2019} thus applies when the loss ports are unobserved.